# Enabling global optical clock networks for fundamental science with seafloor telecommunications cables

Max Tamussino[1], Sean Mulholland[1], Zitong Feng[1], David Lloyd[2], Liam Taylor[2], Valey Kamalov[3], Ian Hill[1], Marco Schioppo[1], Jacques-Olivier Gaudron[1], Cecilia Clivati[4], Davide Calonico[4], Giuseppe Marra[1]*

[1]National Physical Laboratory; Teddington, United Kingdom.
[2]EXA Infrastructure; Dublin, Ireland.
[3]Valey Kamalov LLC; Gainesville, USA.
[4]Istituto Nazionale di Ricerca Metrologica; Torino, Italy.

*Corresponding author: giuseppe.marra@npl.co.uk

**Networks of optical atomic clocks provide a powerful platform for tests of fundamental physics, including searches for variations of fundamental constants, violations of Lorentz invariance, and dark matter. Realising their full potential requires intercontinental comparisons at precisions beyond the capabilities of satellite links. Seafloor telecommunications cables offer a potential route to such comparisons, but their suitability for the required frequency transfer performance has remained unexplored. Using a transatlantic cable connecting Europe and North America, we show that seafloor cables can support optical frequency transfer with performance surpassing state-of-the-art satellite methods by a factor of 50 over optical paths up to 7100 km. We demonstrate this capability on a fibre link carrying live Internet traffic, confirming compatibility with normal telecommunications operation. These results lay the foundation for a global optical-clock network using existing infrastructure, opening new opportunities for planet-scale tests of fundamental physics.**

The detection of variations of fundamental constants or violations of Lorentz invariance would provide evidence for physics beyond the Standard Model and General Relativity and could shed light on the nature of dark matter. The remarkable progress of optical atomic clocks over the past two decades, with the most advanced systems now achieving fractional uncertainties below $10^{-18}$, has opened the possibility of performing these tests with an unprecedented level of sensitivity [1–14]. While individual laboratories and existing continental clock networks already enable powerful tests of fundamental physics, a coherent clock network spanning the Earth would provide access to observables unavailable to isolated laboratories or disconnected regional networks. These include direct measurements of the spatial correlations, propagation signatures, and coherence properties of candidate new-physics signals across continental and oceanic baselines, including ultralight fields and transient topological defects. [1,4,9,11]. Earth-spanning clock comparisons would help distinguish genuine new-physics signals from local environmental perturbations and enable direct tests of their large-scale spatial structure and dynamics. The resulting global network could also connect diverse clock species on different continents, tightening constraints on variations of fundamental constants and providing independent validation of potential discoveries. Implementing such a network requires the ability to compare distant clocks at a precision commensurate with their intrinsic performance. On continental scales, optical-frequency transfer over terrestrial fibre links already enables comparisons at this level [13,15–22]. However, across continents clock comparisons remain reliant on satellite-based frequency transfer, creating a substantial performance gap between the accuracy now reached by optical clocks and our ability to compare them globally [23–25]. While dedicated space-based frequency-transfer systems, such as those currently being tested aboard the International Space Station as part of the ACES mission [26], may offer improved performance in the future, overcoming the limitations of conventional satellite techniques currently still requires clocks to be transported and compared at the same location, restricting both the duration and scope of such measurements [27–29].

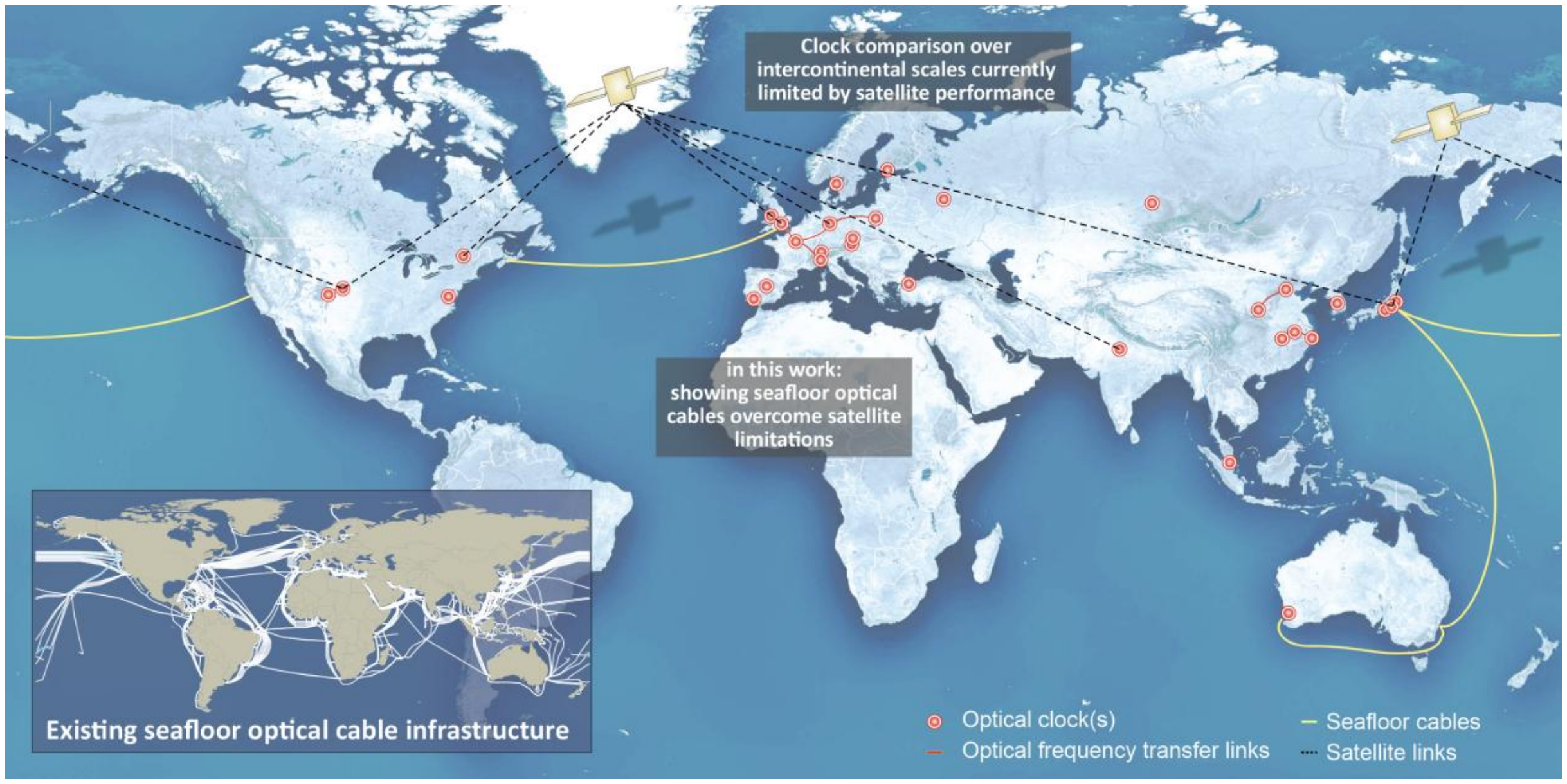

**Fig. 1: Optical atomic clocks and the challenge of intercontinental clock comparisons.** Locations of selected laboratories that have publicly reported operational optical atomic clocks or under development (Table S2). The map intends to illustrate the global distribution of optical-clock research rather than provide an exhaustive census. Existing terrestrial optical-fibre networks support high-precision clock comparisons over continental distances, while intercontinental clock comparisons so far have relied on satellite links, whose performance is the dominant limitation. Submarine telecommunications cables could provide the missing links needed to connect existing regional clock networks into a future Earth-spanning instrument. The displayed seafloor cables (yellow) provide an illustrative representation of existing intercontinental seafloor connectivity. Multiple alternative routes are available through the existing 1.7 million km-long global submarine telecommunications network (inset).

A global infrastructure potentially capable of bridging this gap already exists (Fig. 1). The existing 1.7 million km-long seafloor telecommunications network [30] spans the world's oceans and connects those regions hosting existing or emerging optical-clock networks. A small fraction of this infrastructure could provide a route to global clock comparisons, by providing the missing physical connection between these networks. Whether existing submarine cables can provide the required performance, however, has not been previously tested and cannot be directly extrapolated from terrestrial optical links because of fundamental differences in link topology. Ultra-stable optical frequency transfer techniques rely on actively suppressing environmentally induced changes in the fibre path. This is achieved by measuring the round-trip optical path changes and applying a correction at the transmitting end, thereby compensating for changes experienced at the remote end, provided that the two propagation directions experience nearly identical perturbations (Fig. S2). Measurements on terrestrial links using separate fibres for each direction of propagation have shown that the correlation is insufficient to deliver the transfer precision required for optical-clock comparisons [31,32]. This is likely to be due to splicing chambers and other locations along the link where the two fibres of the telecommunication fibre pair might not follow exactly the same path (Fig. S3). However, when the light is propagated bidirectionally in a single fibre of the fibre pair, the frequency transfer performance can exceed the performance of the best atomic clocks [15]. Hence, in terrestrial clock comparison links, the standard telecommunications architecture is modified to enable bidirectional propagation through the same fibre, by replacing conventional unidirectional optical amplifiers installed along the link with bidirectional ones. Existing seafloor telecommunications cables cannot be modified after deployment and separate fibres must be used for the two propagation directions (Fig. 2A). The design of seafloor cables provides an intrinsically higher degree of symmetry between the optical paths, including within the optical amplification units (repeaters), compared to terrestrial links (Supplementary Materials). However, whether these characteristics provide sufficient correlation for ultra-stable frequency transfer has not been previously explored.

Here, we test this possibility using an operational 5,860-km transatlantic telecommunications cable linking the UK and Canada. We first characterize the environmentally induced frequency fluctuations accumulated across the ocean-spanning cable and then measure the non-common fluctuations between adjacent fibre pairs over optical path lengths of up to 7,100 km. We find that the high correlation between adjacent fibres enable the suppression of environmental fluctuations by up to two orders of magnitude, reaching differential frequency instabilities at the $10^{-18}$ level. This level of suppression shows that seafloor cables can overcome the performance limitations of satellite-based frequency transfer and enable intercontinental comparisons substantially closer to the performance of state-of-the-art optical clocks. Crucially, these measurements were performed on fibre pairs carrying live internet traffic rather than dedicated fibre pairs, opening the possibility of deploying ultra-stable frequency transfer across a wide range of existing submarine telecommunications cables.

## Environmentally induced frequency instability of the intercontinental cable

Figure 2 shows the architecture of the 5,860 km-long EXA South intercontinental seafloor cable between the UK and Canada used in this work. The cable consists of 4 fibre pairs, and each pair uses one fibre for each direction of light propagation. On each fibre, 128 optical amplifiers compensate for the attenuation due to the optical fibre losses. The cable runs in shallow water on continental shelves and reaches water depths down to 5200 m during its travel across the ocean, traversing the mid-Atlantic ridge. More details of the cables are provided in the Supplementary Materials. The one-way fractional frequency instability caused by environmental changes along the transatlantic cable is shown in Fig. 2B and was measured over 45 days using the interferometric setup in Fig. 2A. At the Canadian end, the incoming optical signal is returned through the fibre link in the opposite propagation direction, thereby forming a loop from the UK end. The one-way instability was obtained from the measured round-trip fluctuations divided by two. The environmentally induced instability decreases rapidly with averaging time, reaching a level below one part in $10^{14}$ of the optical carrier frequency after several hours despite the 5,860-km length of the link. Remarkably, the long-term instability is comparable to, and in some cases lower than, that reported for terrestrial metrological links that are much shorter (Fig. 2B). We attribute this to the high thermal stability of the deep seafloor [33]. The instability exhibits a feature at approximately $2 \times 10^4$ s consistent with timescales associated with ocean tides. The measured instability also contains contributions from acoustic noise and temperature fluctuations within the cable landing stations (CLSs) in Southport (UK) and Halifax (Canada). The whole-link measurement therefore provides an upper bound on the environmental instability attributable to the seafloor cable itself.

## Frequency-transfer capability of intercontinental seafloor links

Whether submarine cables can support optical-clock comparisons through active noise cancellation critically depends on the degree of correlation between the environmental perturbations experienced by adjacent fibres of a fibre pair. To measure this fibre-to-fibre differential noise from a single end of the cable, avoiding installations at the opposite end, two fibre pairs are needed as illustrated in Fig. 3A. By forming loopbacks, the differential noise is measured over an optical path length that is twice the physical length of the interrogated cable section. This measured fibre-pair differential noise directly determines the achievable performance of an actively compensated link of the same optical path length. However, including the CLS contribution can lead to an overestimate of the residual instability and thus mask the intrinsic performance of the submarine cable. While the two fibres of a fibre pair run tightly together within the cable, they can be separated over part of their path within the CLS and this can result in a reduced measured correlation between the fibres. The extent of the degradation depends on the specific routing and equipment used in each CLS. To measure the intrinsic frequency-transfer performance limit imposed by the submarine cable architecture, rather than CLS site-dependent factors, we removed the CLS contribution. We achieved this using a technique that can isolate optical changes taking place on chosen sections of the cable. We previously developed this technique for the detection of earthquakes and ocean currents with seafloor cables [34]. The technique exploits return paths already existing in optical repeaters along the cable to obtain loop-back signals, known as High Loss Loop Back (HLLB). Optical changes on the cable sections between chosen repeaters can then be isolated by computing the difference of these loop-back signals.

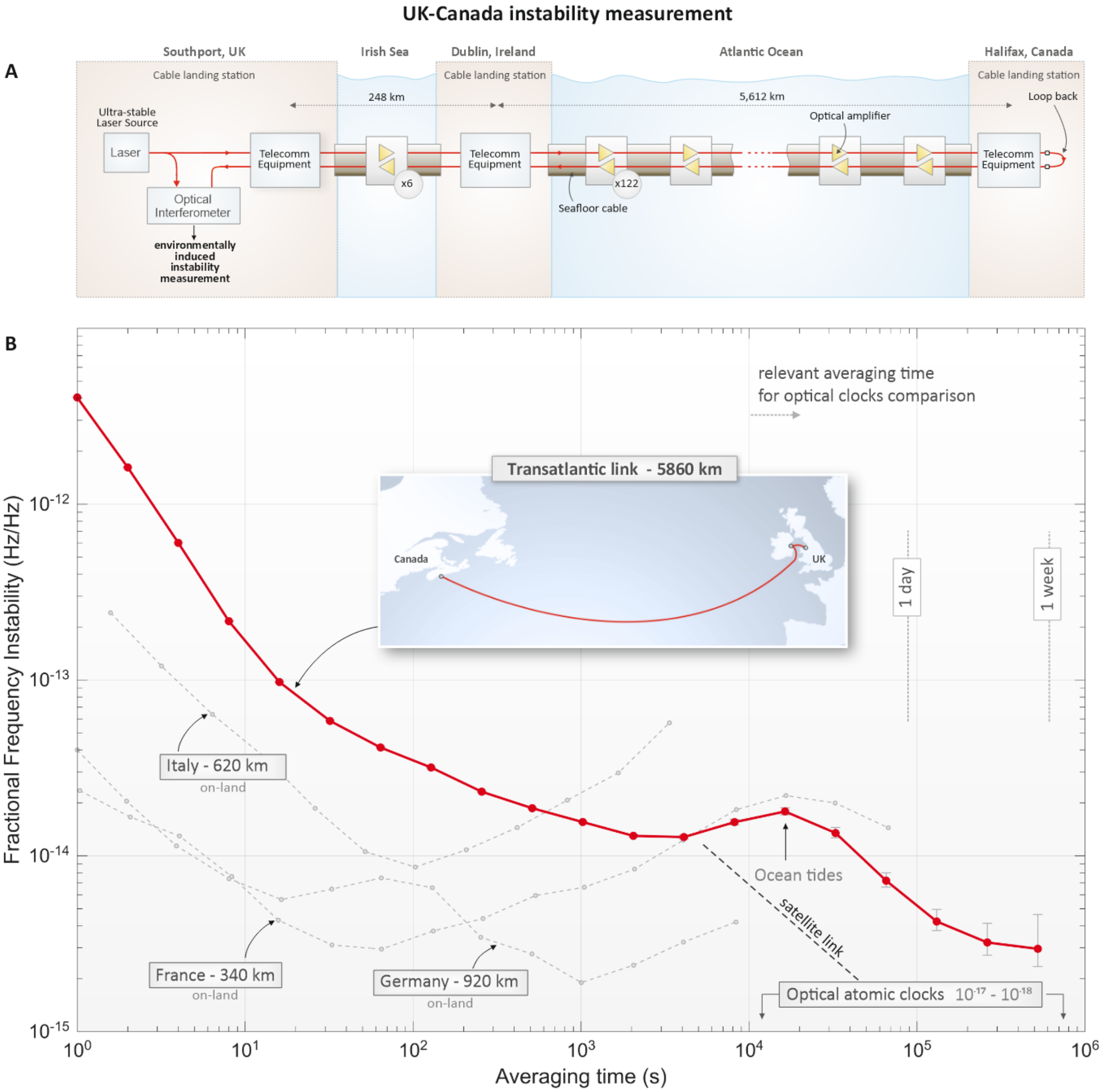

**Fig. 2. Measurement of the environmental frequency instability of the transatlantic UK–Canada submarine optical link.** (**A**) Experimental configuration used to measure environmentally induced optical-frequency fluctuations over the 5,860-km seafloor link. An ultrastable optical carrier launched at Southport, UK, propagates through the Irish Sea and Atlantic sections and is looped back at Halifax, Canada, enabling interferometric measurement at the UK cable landing station. (**B**) Fractional frequency instability induced by seafloor environmental changes (red). The one-way instability is obtained by dividing the measured round-trip instability by two. Grey dashed curves show reported environmentally-induced instability of terrestrial optical-fibre links for comparison. Despite its substantially greater length, the submarine link reaches comparable or lower instability at long averaging times. The increase of instability near $2 \times 10^4$ s occurs on timescales associated with ocean tides. The $10^{-17}$–$10^{-18}$ range indicates the performance reached by optical atomic clocks. Links on land: Italy[35], France [36], Germany [37]. Satellite link [24].

We investigated two optical path lengths, 7,100 km (L1) and 1,830 km (L2), corresponding to physical submarine cable section lengths of 3,550 km and 915 km, respectively. L1 corresponds to typical ocean-spanning distances, such as across the Atlantic and Pacific Oceans. L2 was tested to include inter-country seafloor connections where the distances involved are not ocean-spanning. Figure 4 shows the one-way frequency instabilities for both cable sections, obtained from 24 days of continuous measurements. The one-way instability is obtained by dividing the round-trip instability by two. The dashed traces show the measured environmentally induced instability of FP1 and FP2 (which overlap), while the solid lines show their differential instability, FP1-FP2. For L1, we observe a suppression of common-mode optical changes by a factor of up to 100, with the residual instability reaching less than $1.2 \times 10^{-17}$ at 1 day averaging time. For L2 we measure a suppression factor of up to 140 and a differential instability of less than $9 \times 10^{-18}$ at 1 day. This averaging time is particularly relevant for optical-clock comparisons, which commonly extend over comparable or longer timescales to reduce statistical measurement uncertainty. We also compute the frequency offset between the FPs by taking the difference between the mean round-trip frequency measured on each FP, resulting in $(-3.6 \pm 3.6) \times 10^{-18}$ and $(-2.3 \pm 1.7) \times 10^{-18}$ for L1 and L2 respectively. The very high fibre-to-fibre correlation observed here is a consequence of characteristics common to seafloor telecommunications cables, where the fibres are co-located within a small inner tube and follow closely matched optical paths. While the outer design of the cable armouring can change from cable to cable, the inner layer where the fibres are hosted is very similar across designs (Fig. S1). Some variability exists in the repeater design that might lead to different results in some cases. The cable used in our tests crosses the Mid Atlantic Ridge (MAR), which causes significant current-induced optical changes due to cable sections straddling across significantly uneven bathymetry [34]. Indeed, analysis of individual cable sections indicates that the MAR region dominates the residual instability of L1 at averaging times below $3 \times 10^4$ s, showing that the instability is not uniformly distributed along the link and suggesting that cable route and local bathymetry can influence frequency-transfer performance. To benchmark this performance against the satellite-based frequency transfer methods, in Fig. 4 also we show the transfer instability achieved by the Precise Point Positioning with integer ambiguity resolution (iPPP), currently the best-performing satellite-based technique. The differential instabilities measured over both optical path lengths surpass intercontinental iPPP performance by a factor of 50 at one day of averaging and up to several orders of magnitude at shorter time scales. The demonstrated transfer instability remains above the systematic uncertainty of the very best optical clocks but significantly reduces the gap between these clocks and the techniques currently available for intercontinental frequency transfer. The high fibre-to-fibre correlation shows that the use of separate fibres in seafloor cables does not constitute a fundamental obstacle to high-precision intercontinental optical-clock comparisons. At timescales below approximately 10 s the achieved frequency transfer instability will be limited by the round-trip time of the whole link (Fig. S10).

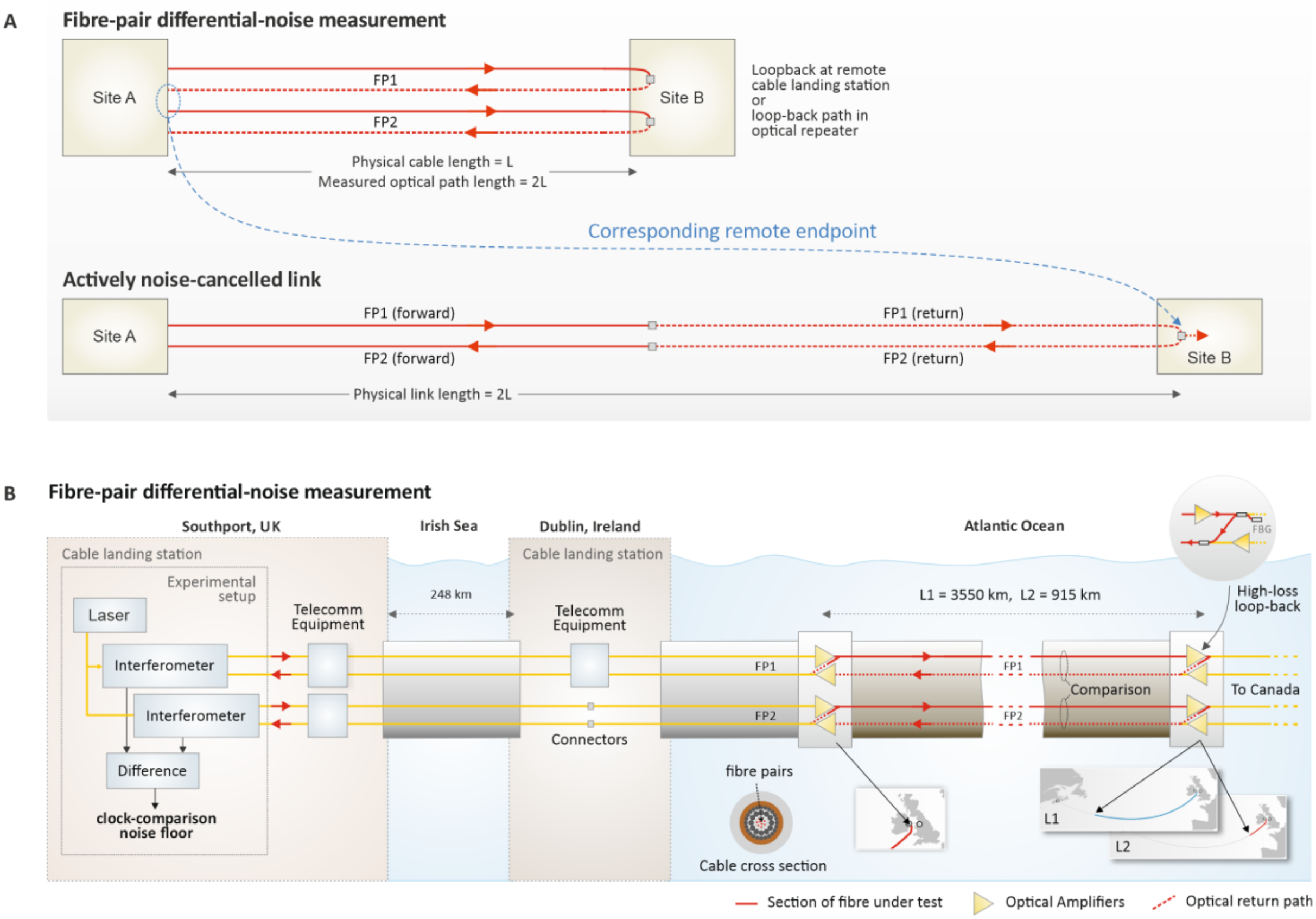

**Fig. 3. Fibre-pair differential-noise measurement and its relation to actively noise-cancelled frequency transfer.** (**A**) For a physical cable section of length $L$, the loopback configuration measures this differential noise over an optical path of length $2L$. The measured differential noise directly determines the residual noise of an actively noise-cancelled link of physical length $2L$. The dashed blue line indicates the corresponding remote endpoint of the noise-cancelled link. (**B**) Two fibre pairs (FP1 and FP2) are interrogated from the Southport cable landing station using optical return paths in the cable repeaters. Differencing signals returned from selected repeaters isolates the optical-frequency fluctuations accumulated over the cable section under test while excluding contributions from the cable landing stations and preceding sections of the cable not under test. The differential fluctuations between FP1 and FP2 provide the residual fibre-to-fibre noise relevant to noise-cancelled frequency transfer. Telecom equipment: operator-installed optical devices in the cable landing station, used to condition and combine telecommunications data and interferometric signals. FBG: Fibre Bragg Grating-based retroreflector.

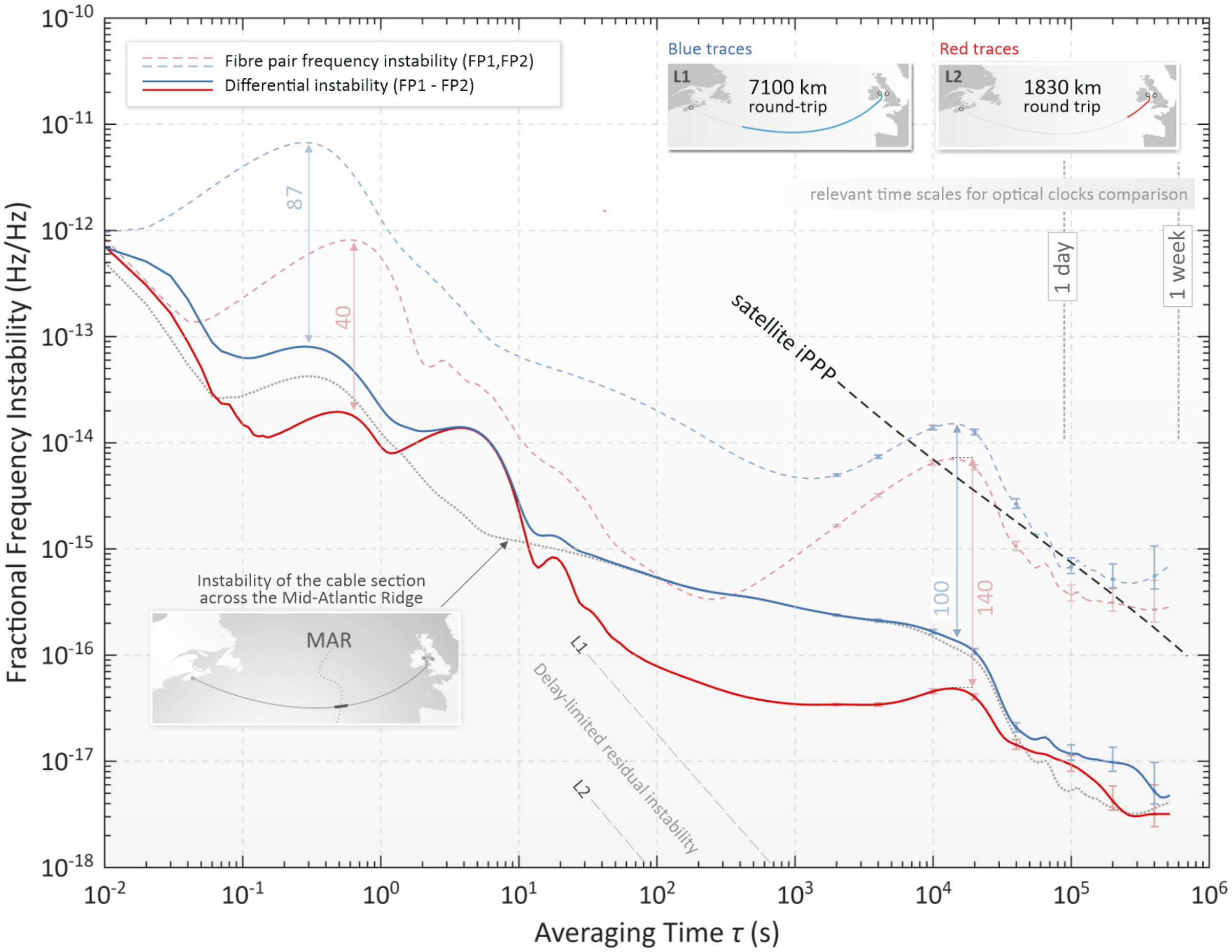

**Fig. 4. Frequency-transfer performance achievable over intercontinental seafloor links.** One-way fractional frequency instability for the 7100 km (blue) and 1830 km (red) optical paths. Coloured dashed curves show instability of each fibre pair and solid curves the residual instability between fibre pairs, which reaches the $10^{-17}$ level after 1 day of averaging, approximately 50 times lower than state-of-the-art satellite transfer performance over intercontinental distances (iPPP, black dashed line) [24]. The one-way instability is obtained by dividing the measured round-trip instability by two. The numbers next to the vertical arrows show the level of measured common-mode suppression of two of the largest environmental contributions to instability, arising from microseisms (~5 s) and tides (~0.5 s and ~$10^4$ s) [34]. The contribution of the cable section crossing the Mid-Atlantic Ridge is shown by the dotted curve, dominating the instability of L1 for timescales between tens and a few thousand seconds. The delay-limited instability of active noise cancellation is negligible with respect to fibre-pair residual instability at time scales relevant for optical clock comparisons (Fig. S11). The maps show the cable sections under test. The corresponding optical path lengths are twice the mapped cable lengths because the signal is looped back. More details on the common-mode suppression and delay-limited instability in Materials and Methods. In practical implementations, differential noise within cable landing stations may require additional suppression if it limits the overall comparison performance.

## Conclusions

We report measurements of environmentally induced frequency instability in an optical carrier transmitted through an ocean-spanning submarine telecommunications cable and demonstrate the achievable performance, over optical path lengths of up to 7,100 km, when using conventional noise-cancellation techniques on existing internet traffic-carrying seafloor infrastructure. We show that frequency transfer through submarine cables offers a 50-fold improved performance compared to state-of-the-art satellite-based methods over intercontinental distances, providing a route to overcome a key limitation that has so far prevented optical clocks on different continents from being compared to commensurate level of accuracy. These measurements were performed on fibre pairs carrying live internet traffic, demonstrating that optical-clock links can be established on operational submarine telecommunications infrastructure without disrupting its primary communication function. Our results show that the existing submarine cable network could provide a backbone for intercontinental optical-clock comparisons. By linking regional optical-clock ensembles across intercontinental distances, an Earth-spanning network would enable measurements of the spatial correlations and coherence of the signals of interest across continental and oceanic baselines, improving sensitivity and resilience to local environmental perturbations compared with regional networks alone. The combination of continuous measurements, multiple intercontinental baselines, and comparisons among diverse clock species could further enhance sensitivity to correlated signatures of dark matter and variations of fundamental constants by enabling coherent averaging across a global network, testing spatial coherence over planetary scales, exploiting the complementary sensitivities of different atomic transitions, and increasing confidence in potential discovery through independent verification across geographically distributed observatories.

## Acknowledgments

We thank Tim Dickenson and Mark Cox at EXA Infrastructure cable landing station in Southport for significant support with our tests on the EXA South cable. We thank Alexandra Tofful, Rachel Godun, Helen Margolis, Setnam Shemar, Antoine Baudiquez at the National Physical Laboratory for very useful discussions.

## Funding

NPL: UK government Department for Business, Innovation, Science and Trade through the National Measurement System Programme. INRIM: Italian Ministry of Research on the project Italian Quantum Backbone.

# Supplementary Materials

## Summary of measurements

Table S1. Summary of measurements shown in this work.

| Dataset | Cable length<br>(km) | Optical path<br>(km) | Duration<br>(days) | Fibers | Purpose |
|---|---|---|---|---|---|
| **Whole cable**<br>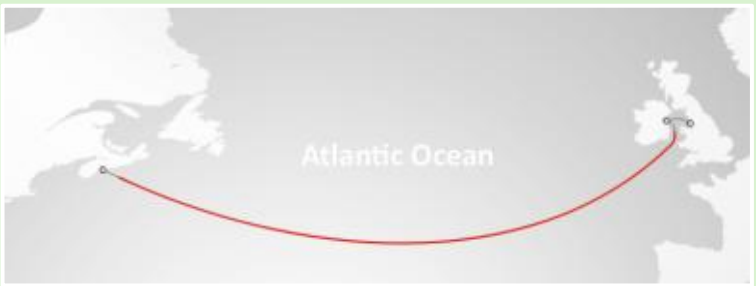 | 5,860 | 11,720 | 45 | one FP only | Environmentally induced link instability |
| **L1**<br>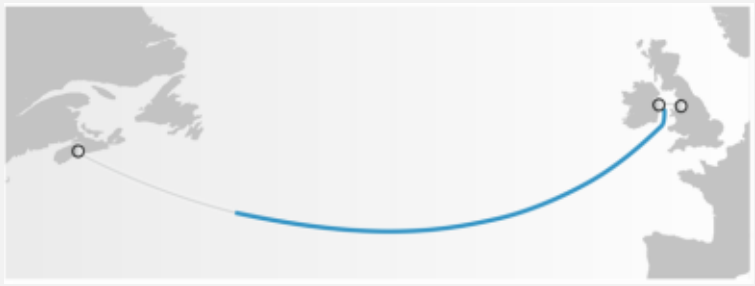 | 3,550 | 7,100 | 24 | FP1, FP2 | Differential instability between FPs |
| **L2**<br>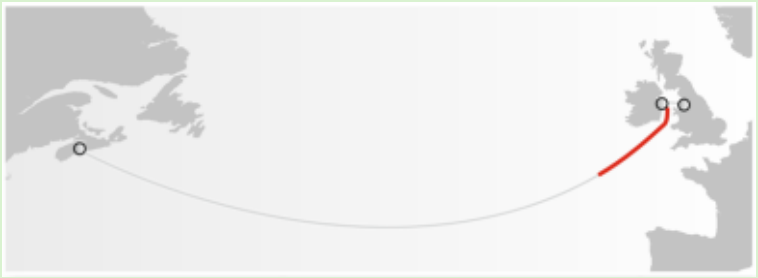 | 915 | 1,830 | 24 | FP1, FP2 | Differential instability between FPs |
| **MAR** | 444 | 888 | 24 | FP1, FP2 | Localisation of instability source |
| **Southport CLS** | 24 | 48 | 7 | FP1, FP2 | CLS contribution |
| **Dublin CLS** | 37 | 75 | 7 | FP1, FP2 | CLS contribution |

## EXA South cable details

The cable, installed in 2000, used alternating optical fibre types (Large Mode Field, LMF, High Dispersion, HDF, and Non-dispersion shifted, NDSF) to manage optical power and dispersion across the link. Land-installed sections of the cable at both the Canada and UK end cumulatively account for less than 33 km and run in underground ducts to the CLS. The seafloor cable is connected to the terrestrial cable in a small service chamber buried under the beach. The seafloor cable is organized in two sections: a 248 km-long cable between Southport, UK, and Dublin, Ireland, and a 5,612 km-long cable from Dublin to Halifax, Canada. A total of 128 erbium-doped fibre amplifier (EDFA)-based repeaters are installed on the link to compensate for the fibre loss (approximately 0.2 dB/km), 122 and 6 in the Dublin-Halifax and in the Southport-Dublin sections respectively. The average span between repeaters is 46 km. The cable runs for approximately 1,000 km and 250 km on the European and North American continental shelfs respectively, for a maximum water depth of approximately 250 m. The remaining ~4,600 km of the cable runs in deep water with a depth of up to 5,200 m. The cable crosses the Mid-Atlantic Ridge where the depth of the seafloor varies from 3,740 to 2,330 m. The cable employs different levels of armour depending on water depth, ranging from heavy rock-armour near the coastlines, where damage from ship anchors and fishing trawlers is more likely, to lightweight armour in deeper waters, where the cable diameter is less than 20 mm. To the best of our knowledge, in shallow waters the cable was buried for most of its length at a depth ranging from 0.3 to 1.8 m, during its installation. In deep waters (depth greater than 1,500 m) it is simply resting on the sea floor. Over the years, it is conceivable that deep water sections might become covered by a layer of soft sediments transported by currents. Similarly, buried sections might become exposed.

## Seafloor cable fibre arrangement and correlation

The 8 optical fibres of the EXA South cable are confined within a copper tube only a few millimetres in diameter. The fibres are immersed in a high viscosity gel which provides support and water ingress protection.

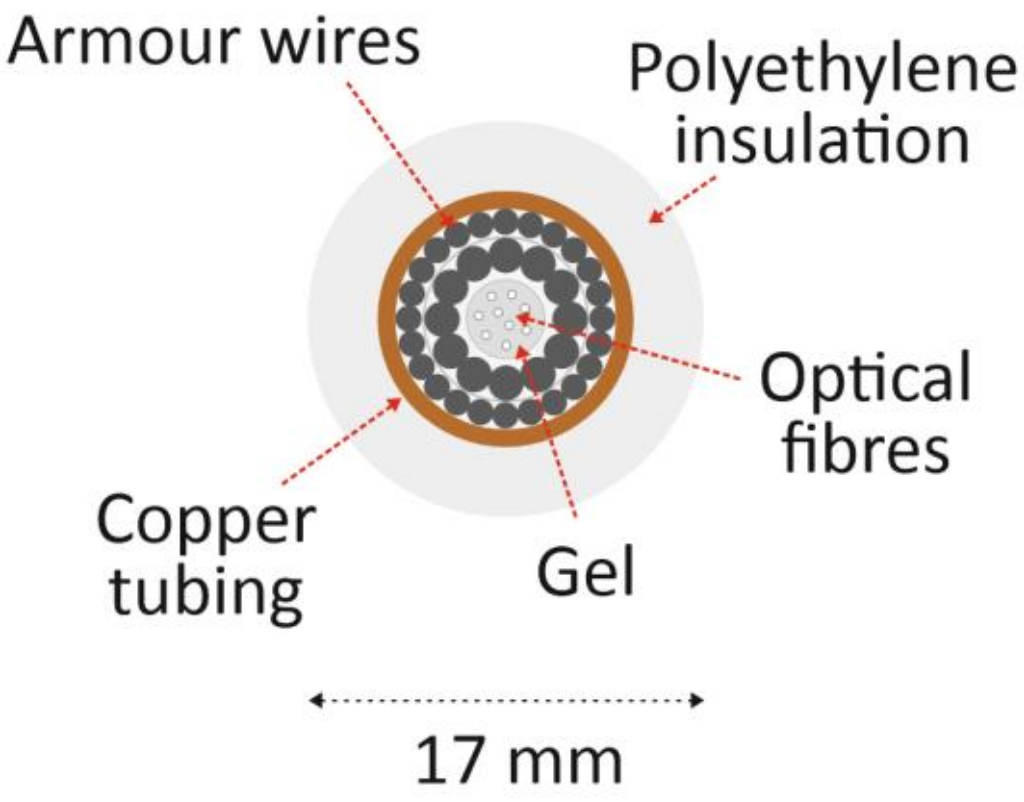

**Fig. S1. Cross section of the lightweight (LW) seafloor cable**. The illustration shows the protective polyethylene outer layer, copper tubing, steel wire-based armour and optical fibres immersed in gel. While a heavier-armoured cable is used in shallow waters, the largest fraction of the UK-Canada cable consists of LW cable.

Whilst different cables can have different numbers of fibres and different types of armouring, the innermost layer, where the fibres are hosted, typically constrains the physical separation to the millimetre-scale or below across all models. This separation among fibres is significantly smaller than typical wavelengths of acoustic environmental noise at the seafloor (which does not typically exceed tens of Hz on the seafloor), which can range from tens to hundreds of meters, leading to a high level of correlation. At timescales relevant for optical clock comparison (a few hours to days), thermal processes dominate and even higher correlation can be expected.

## Operating principle of noise cancellation in unidirectional and bidirectional links

When light is propagated in an optical fibre, environmental factors, such as temperature, vibrations and pressure, introduce additional phase noise on the optical carrier. This link noise needs to be removed to enable the comparison of distant clocks at their level of stability and accuracy. To achieve this, the round-trip environmental noise is measured and actively compensated for at the transmitted end with a feedback loop. Crucially, the level of environmental noise suppression that is achieved at the receiving end of the link depends on the correlation level of the optical frequency changes experienced by the light between the two directions of propagation. For this reason, to achieve the demanding performance required for the transfer of optical clock signals, light is typically propagated bidirectionally in the same fibre in clock comparison links.

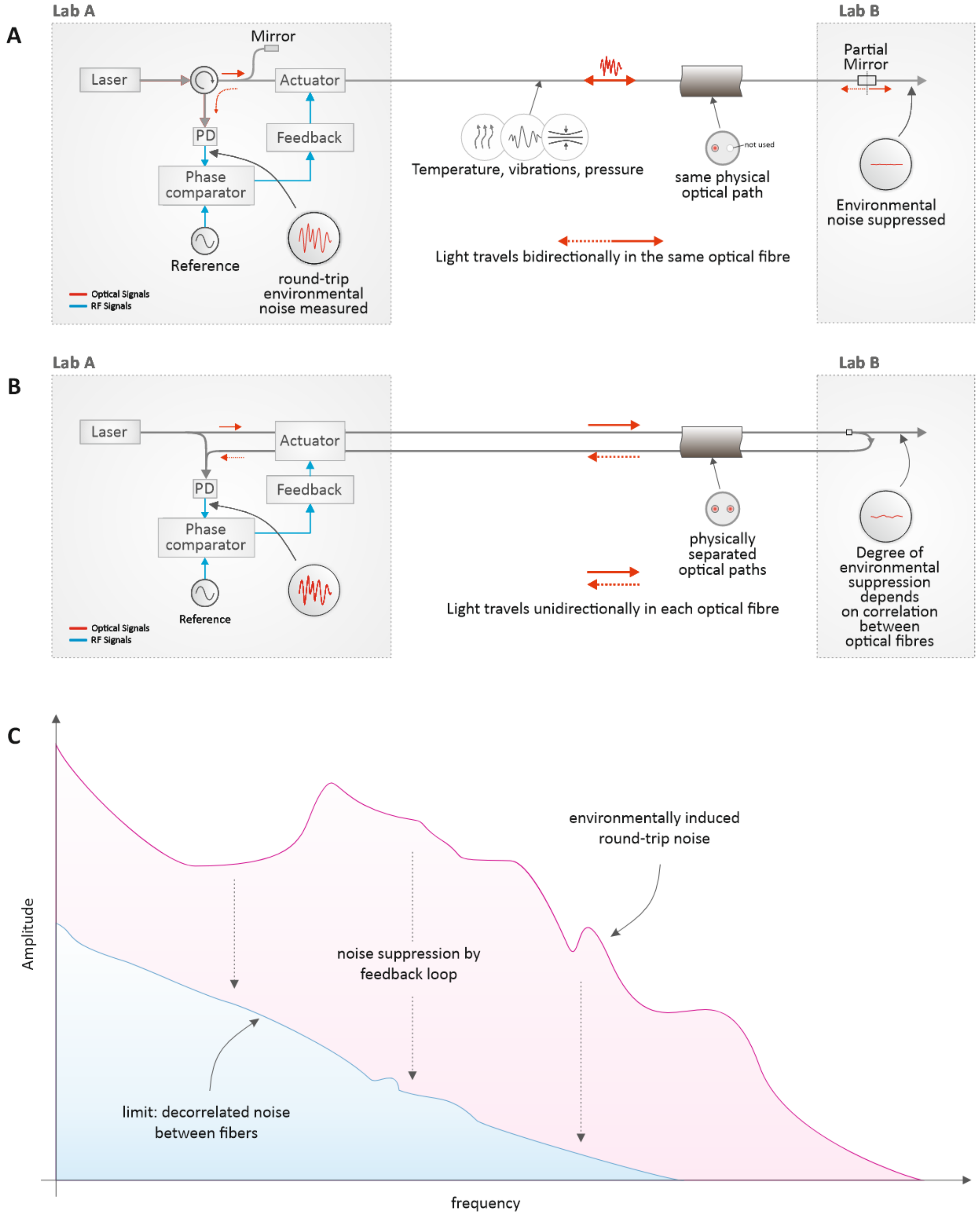

**Fig. S2. Operating principle of a noise-cancelled optical link for ultra-stable frequency distribution.** (**A**) The optical carrier from a laser in Lab A is propagated to the user and partially retroreflected. The returned light is combined with the local laser (via a mirror and a circulator) on a photodetector. This enables the measurement of the round-trip environmentally induced optical phase changes. The measured changes are then used, via a feedback loop, to impose a change of same amplitude but opposite sign via an actuator (typically an acousto-optic modulator). Propagating the light in the same fibre maximizes the correlation between the noise measured in both directions, such that the noise at the Lab B is the same as half of the round-trip noise measured in Lab A for time scales longer than the round-trip delay. (**B**) If light is propagated through two different fibres, one for each propagation direction, the noise cancellation performance will depend on the level of correlation of the measured changes between the fibres. For links installed on land, this is normally insufficient for optical clock comparisons. (**C**) Illustration of the correlation-limited performance. The environmentally induced frequency noise in a link can be suppressed only down to the level imposed by the uncommon noise between the two propagation directions. Performance limitations due to the round-trip delay [38] are not shown in this illustration.

For optical fibre links on land, the correlation level of adjacent fibres and the corresponding level of environmental noise suppression achievable was previously characterized in [31,32]. In these measurements, it was found that the correlation is insufficient for optical clock comparisons. This is largely because the two fibres do not always travel together but they might become separated in junction chambers and huts along the link, decreasing the correlation of the phase changes experienced between them.

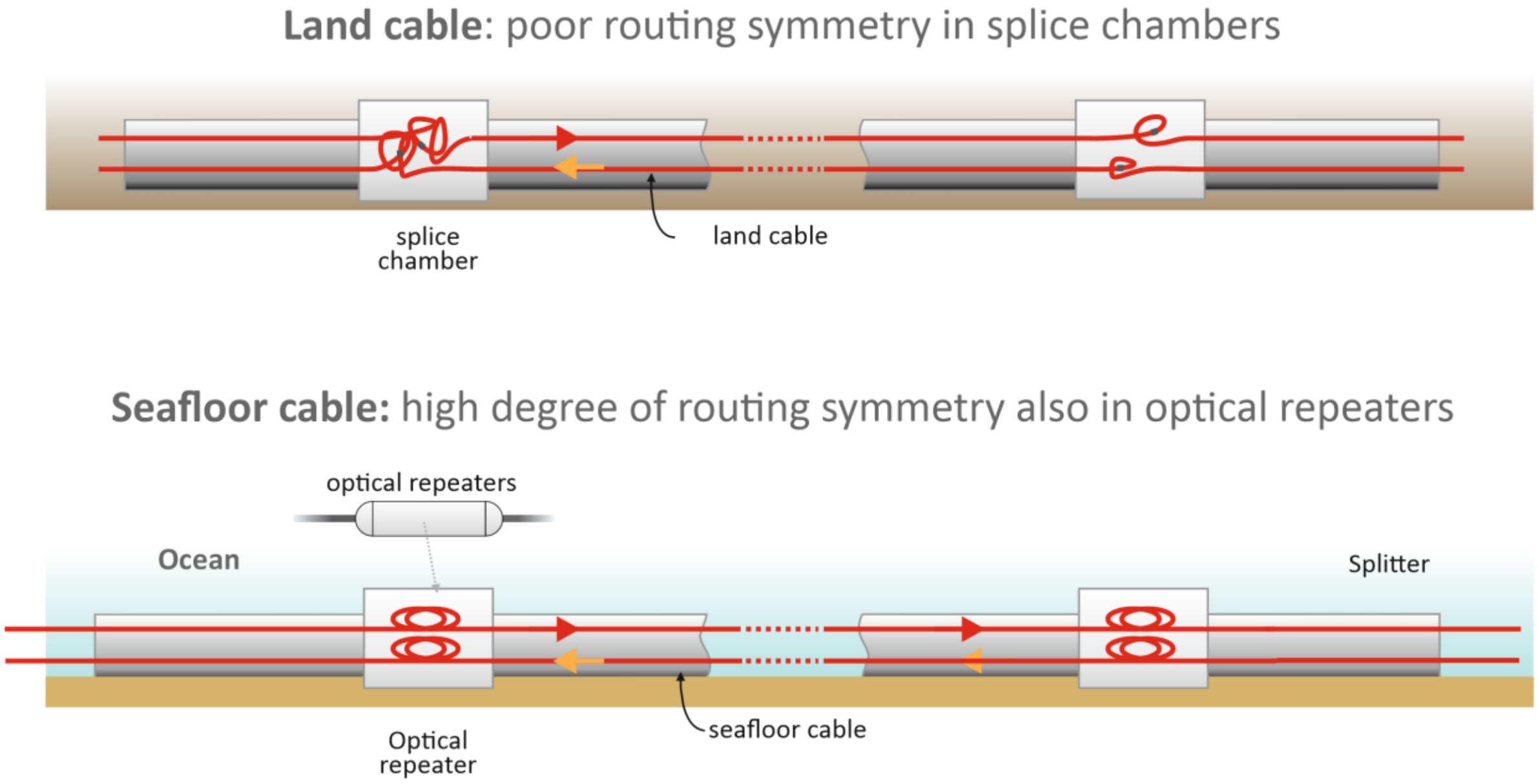

**Fig. S3. Routing symmetry comparison**. In terrestrial cables the high degree of routing symmetry of the fibres can be compromised in splice chambers, where fibres get separated for coiling and splicing. In seafloor cables the degree of routing symmetry is expected to be higher by design.

## Modifications required to enable a standard telecommunication link to be used for clock comparison

Standard telecommunication links do not propagate light bidirectionally and use two separate optical fibres, one for each direction of propagation. Links longer than 80-100 km require light amplification to compensate for fibre losses (approximately 0.2 dB/km). This is achieved with unidirectional optical amplifiers installed in data centres and huts along the link. On land, to enable bidirectional propagation of light in the same fibre, these optical amplifiers are replaced with bidirectional ones. When the fibres carry internet traffic, optical filtering can isolate the spectral bandwidth for a noise-cancelled link. Bidirectional amplifiers are used only on this signal path, while the rest of the available optical bandwidth uses unidirectional amplifiers. This topology change is illustrated in Fig. S4.

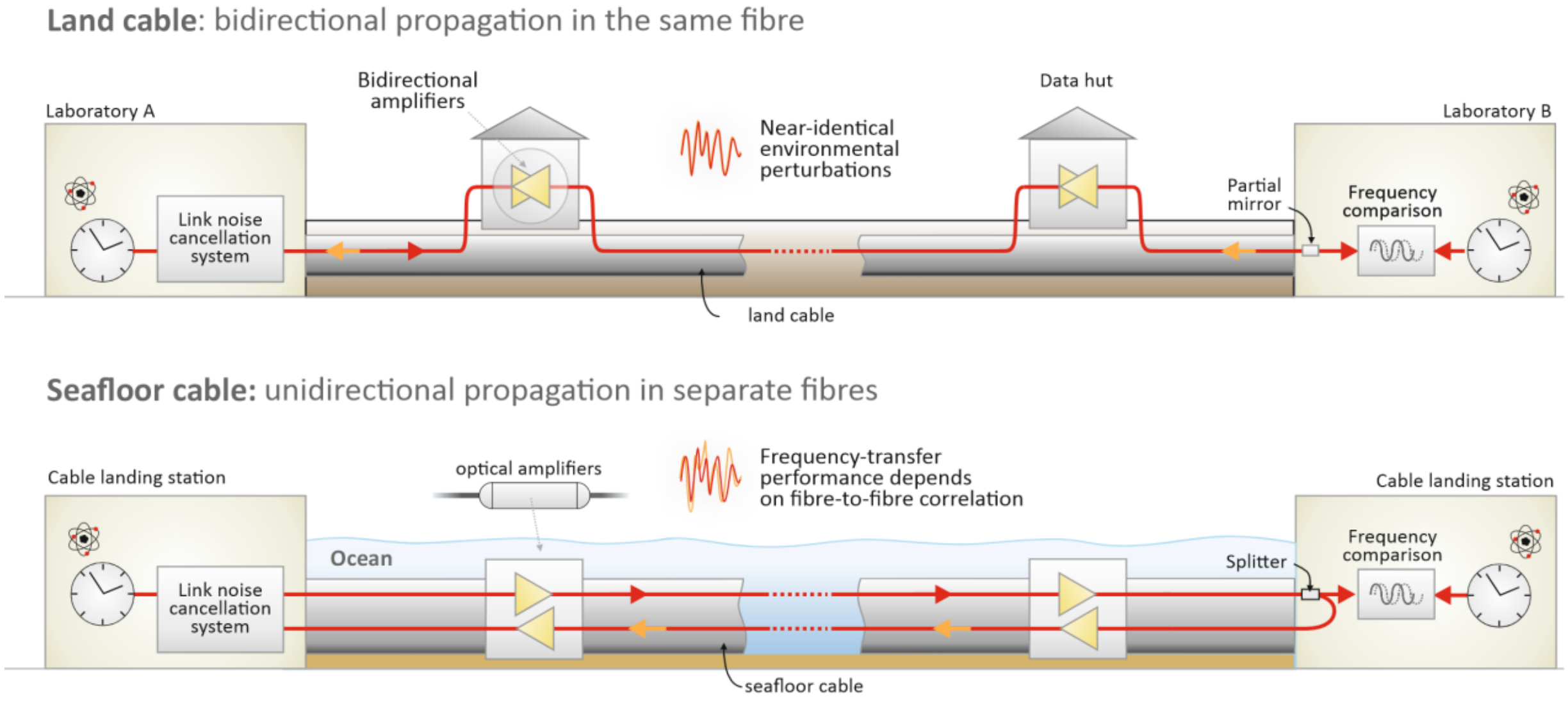

**Fig. S4.** Illustration of the difference between how noise-cancelled links can be operated on land and on seafloor cables. On land, bidirectional propagation in the same fibre is achieved by replacing standard unidirectional amplifiers with bidirectional ones. Only one of the fibres of the standard telecommunications fibre pair is used. In a seafloor cable this is not possible and two fibres, one for each direction of propagation, need to be used.

## Whole UK-Canada cable frequency instability and phase noise measurement setup

The setup used for the whole UK-Canada cable measurements is shown in Fig. S5. The laser source used for these tests was a commercial narrow-linewidth fibre laser phase locked to a high-finesse transportable Fabry-Perot Ultra-Low Expansion (ULE) glass cavity developed at NPL. These source exhibits a frequency instability of parts in $10^{15}$ at 1 s and a frequency drift below 100 mHz/s. Light from this source is injected into the seafloor cable through coupling telecommunication equipment, so that it can be combined with existing data-carrying carriers. At the Canada end, the incoming light is reinjected into the second fibre and returned to the UK end of the link. Here, it is combined with that from the ULE cavity-based optical reference on a photodetector and the environmentally induced optical phase perturbations accumulated along the link are measured. To create a radio-frequency (RF) beat, whose environmentally induced changes can be directly measured by a frequency counter, the local reference is frequency shifted by 40 MHz with an acousto-optic modulator (AOM). The resulting RF beat is then filtered with a band pass filter and measured by a high-resolution dead-time free RF frequency counter (K+K) with a gate time of 10 ms. Slow polarization changes induced by temperature changes on the seafloor and land sections of the cable caused the signal-to-noise ratio (SNR) of the RF beat to change over time. To enable continuous long-term measurements, the optical signal returned after a round trip in the link was combined with the local reference on two different polarizations, as shown in Fig. S5, obtaining two separate RF beats from PD1 and PD2. An optical hybrid, which decomposes the returned signal into orthogonal polarizations, and thus ensures an RF beat is always available from either PD1 or PD2, was not available at the time of this test. However, a polarization controller was used on one of the two arms and set such that the amplitude of the RF beat from PD1 is maximized when that from PD2 is minimized. In post-processing, the best of the two available beats was chosen at any point in time, leading to an uninterrupted 45 day-long frequency measurement of the link. When the SNR of an RF beat was too low (approximately 20 dB in a 100 kHz resolution bandwidth), the frequency counter was unable to correctly perform the measurement, leading to large frequency errors. However, in these occurrences, a suitable measurement was available from the second RF beat, which had sufficiently high SNR.

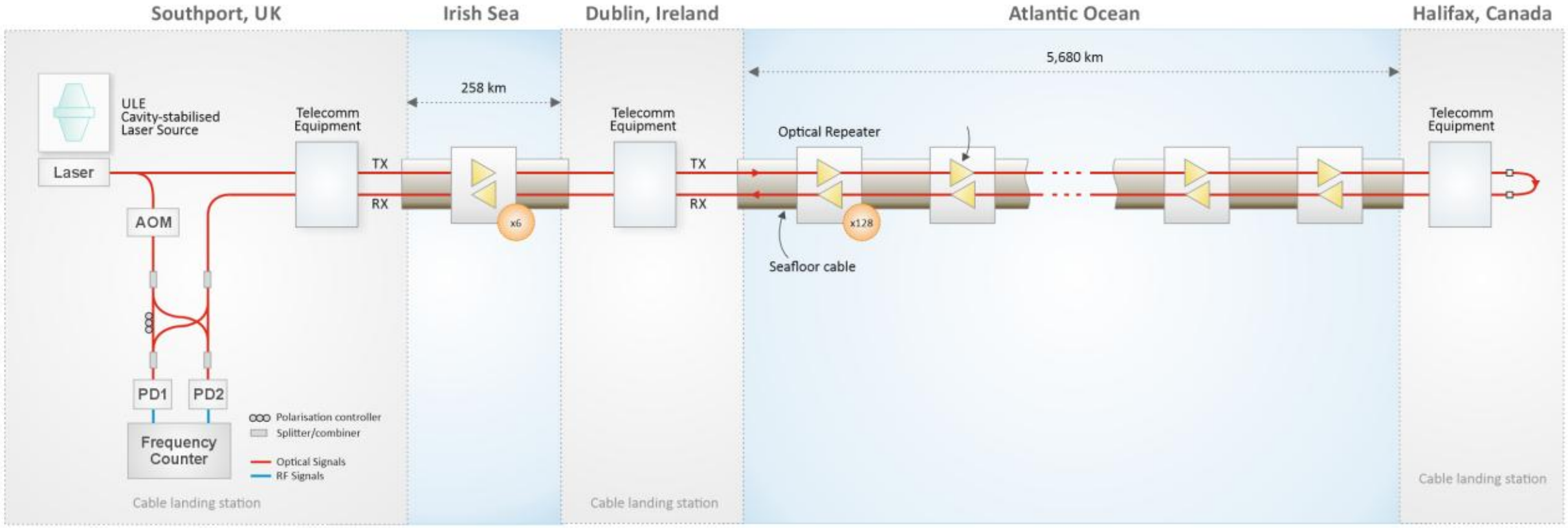

**Fig. S5. Experimental setup for the environmentally induced frequency instability measurement of the UK-Canada link.** Orange circles indicate the number of repeaters for the cable section shown. Telecomm Equipment: chain of active and passive devices to spectrally combine the optical carrier from our experimental setup with the data traffic carried by the cable; CLS line equipment AOM: acousto-optic modulator; PD: Photodetector; TX: transmitting fibre; RX: receiving fibre.

## Phase noise measurement

The round-trip phase noise of the whole Southport-Halifax intercontinental link is shown in Fig. S6, obtained from the phase/frequency counter set with a 10 ms gate time. For offset frequencies from 1 mHz to 0.1 Hz the phase noise exhibits a $1/f^2$ slope, indicating a random walk of phase behaviour, typical of temperature-induced phase changes. We observe a substantial amount of noise in the 0.1 Hz to 3 Hz region, which we attribute to “strumming” of the cable in presence of deep ocean currents [34,39] .

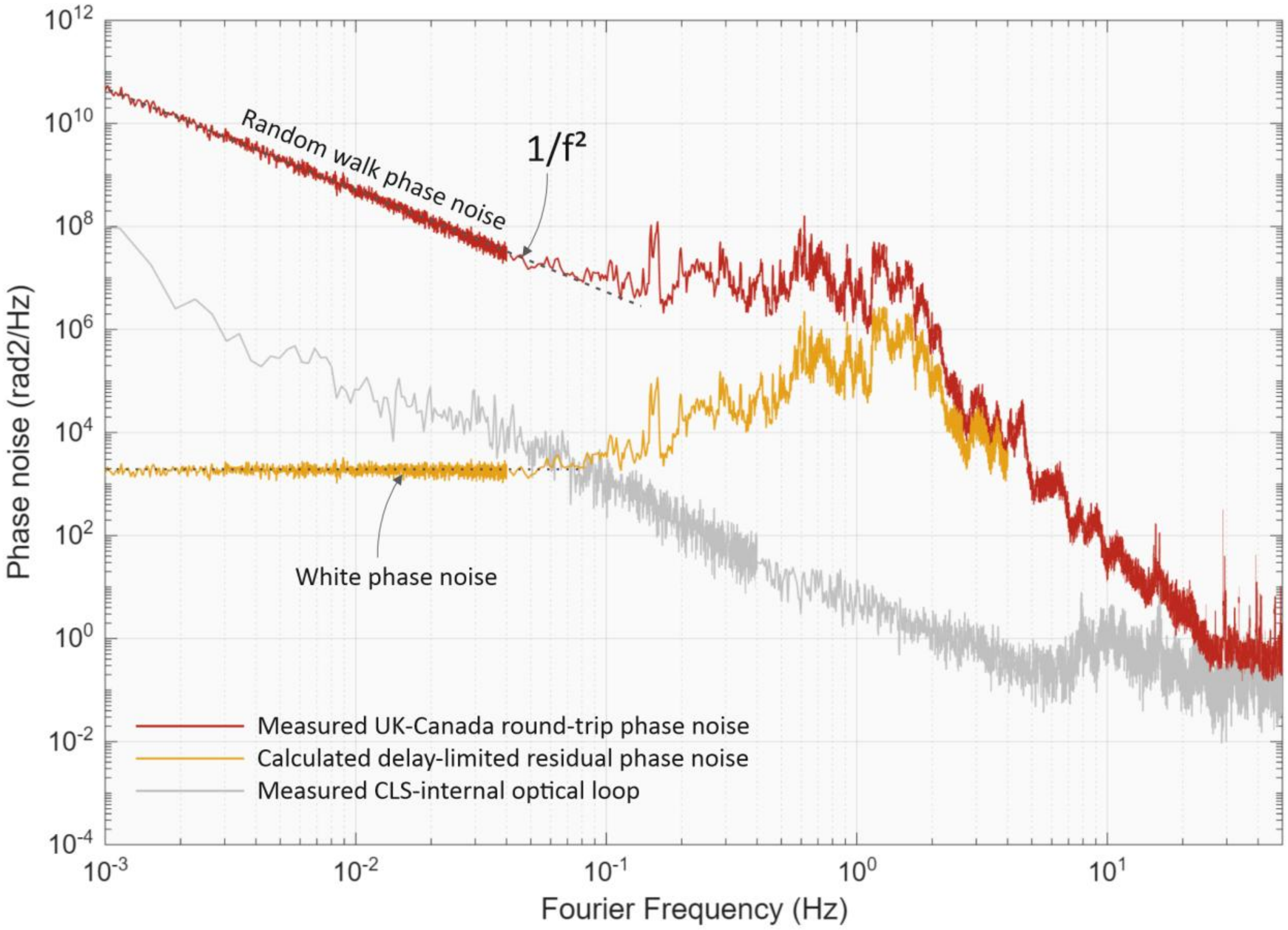

**Fig. S6. Phase noise measurements.** Environmentally induced phase noise of the UK-Canada intercontinental seafloor link (red). Delay-limited phase noise that would be achieved by actively compensating the environmental noise (yellow) [38]. Phase noise of the cable landing station monitoring loop (grey).

High level of acoustic noise is present in the CLS, arising from the air conditioning system and equipment fans. In order to measure the contribution of this acoustic noise to the measured phase noise and instability of the UK-Canada link, we installed a 50-m-long optical fibre pair (duplex patch cord) between the interferometric equipment rack used for the tests and the location at which the seafloor cable enters the CLS, where the fibre ends are joined together. This additional fibre loop follows the same route as the fibre pair used to link the equipment to the seafloor cable. By performing interferometric measurements on this loop, the phase variations due to temperature and pressure changes in the CLS were measured synchronously with those on the seafloor cable and then subtracted from the latter. The noise measured on the CLS optical loop is substantially below the noise of the UK-Canada link for offset frequencies up to a several Hz. For higher frequencies, some contribution of the noise induced on the link in cable landing stations cannot be safely excluded. Indeed, additional noise from the cable landing stations in Halifax and Dublin might increase the noise shown in Fig. S6 in this frequency range. A similar level of noise can be expected in Halifax with respect to Southport. However, a higher level could be expected from the cable landing station in Dublin as it is a larger and busier facility.

## Frequency instability measurements

The instability is calculated by means of the Modified Allan Deviation (MDEV). For the FP differential measurements, we used the overlapping MDEV to provide enough resolution to reveal details of any periodic behaviour, such as tidal-induced instability. We also computed the MDEV at discrete time scales to obtain error bars which cannot be computed correctly with the overlapping MDEV as in this latter case samples are no longer uncorrelated. For the whole-cable measurements commercial dead-time free counters were used. For the FP1-FP2 differential measurements the counters were implemented in the Field Programmable Gated Array (FPGA) used for the acquisition and processing of the interferometric signals.

## Repeater-to-repeater interferometric measurement technique

Modern optical repeaters in seafloor cables incorporate a Fiber Bragg Grating (FBG)-based retroreflector, which allows for a portion of the signal travelling in one fibre to be returned via the second fibre, enabling signal loops to be established between the transmitter on land and the repeaters along the cable. These return paths are used by the cable operators to periodically check the health of the EDFA within the repeaters, by enabling the measurement of their optical gain. Typically, two FBGs are used at the high and low end of the available EDFA bandwidth (typically 1530-1560 nm), enabling two corresponding wavelength-specific return paths. In our tests, the wavelength of the return path used for the measurements was 1560.61 nm.

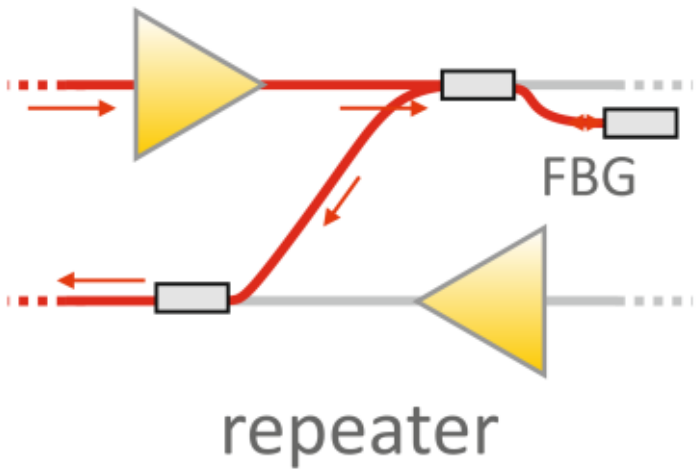

**Fig. S7. Illustration of the Fiber Bragg Grating-based loop-back path in the repeater.** The incoming amplified signal from the left is split and sent to a FBG reflector, which then is injected into the second fibre. This return path typically introduces a loss of 30 to 40 dB. The same architecture is repeated for signals coming from the opposite direction (lower fibre). Additional attenuators in the return path and lower fibre FBG loop-back path are not shown.

To isolate the environmentally induced changes on the cable only, we used a span-wise technique that we previously developed for seismic detection with seafloor cables [34]. We injected a frequency/swept optical carrier into the TX fibre of each fibre pair (FP). This signal is retroreflected by the FBG in each repeater and returned signals (RX fibre) are recombined with the swept-frequency source in a coherent/detector (Fig. S8). A RF comb is obtained, where each frequency corresponds to a repeater along the cable. The beat frequencies are then filtered and their frequency measured using a multi-channel FPGA-based high-resolution dead time-free frequency counter, which was developed in-house. The difference between beat pairs is computed to isolate the environmentally induced changes within cable spans between the corresponding repeaters.

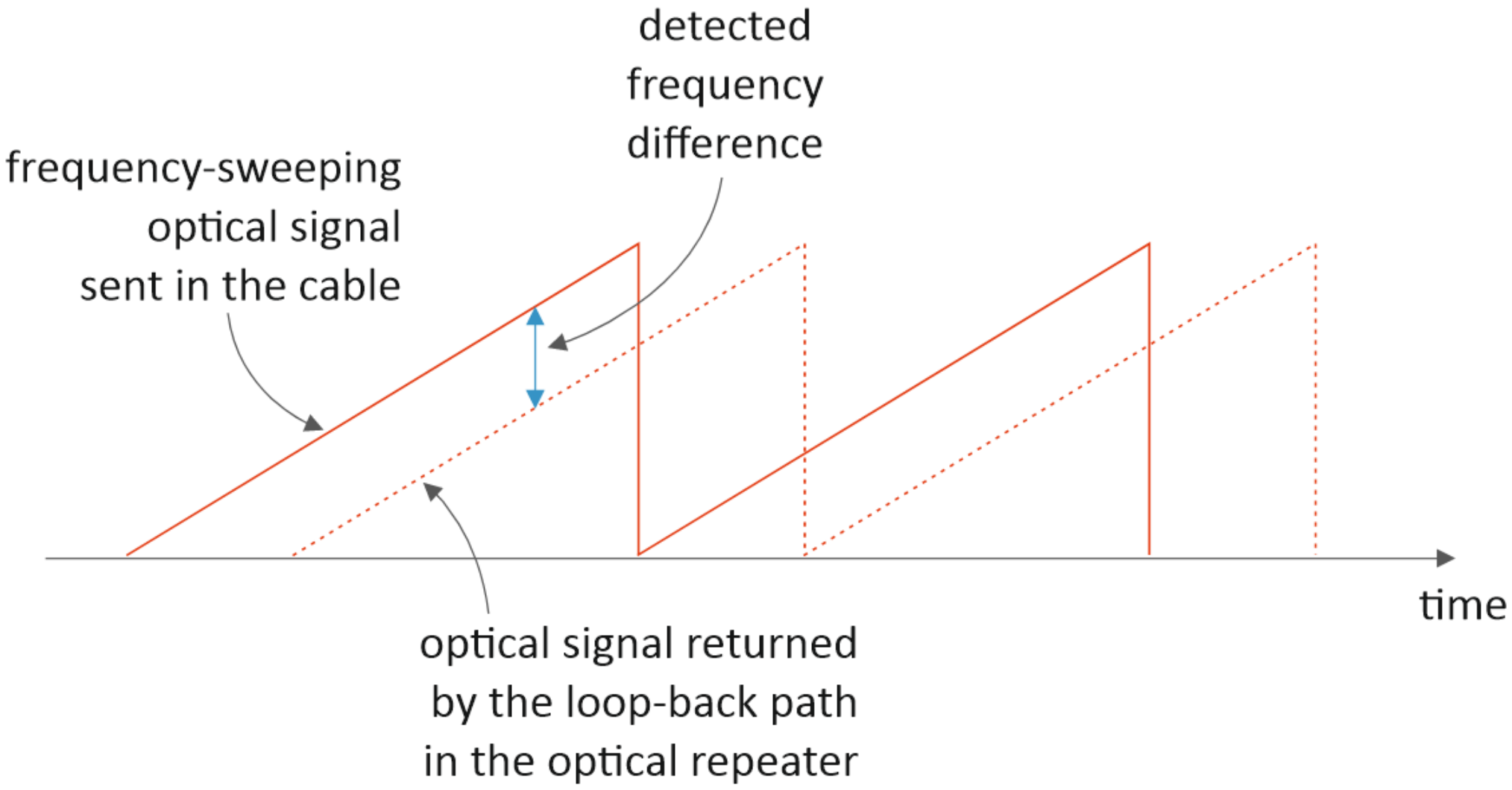

**Fig. S8. Principle of operation for resolving return signals from retroreflectors in the optical repeaters along the cable.** A frequency-swept optical carrier is transmitted through the cable. Interference between the transmitted carrier and the signals reflected from the repeater retroreflectors generates beat notes whose frequencies are proportional to the corresponding round-trip delays. The different delays associated with each repeater produce distinct beat frequencies, resulting in a frequency comb that allows the individual reflections to be resolved.

The RF comb frequencies can be directly mapped to individual repeaters and consists of two contributions. The first term is the OFDR frequency offset that is proportional to changes in the optical path length $\text{OPL} = 2nL$:

$$f_{OFDR} = \frac{k}{c} \cdot \text{OPL}$$

where $k$ is laser frequency chirping rate in Hz/s, $n$ is the index of refraction and $L$ is the length of the optical fibre. The second term is proportional to the rate of change of the optical path length:

$$f_{Doppler} = -\frac{f_{opt}}{c}\frac{d(\text{OPL})}{dt}$$

where $f_{opt}$ is the frequency of the optical carrier.

To evaluate the performance for conventional clock-comparison frequency transfer techniques, the OFDR need to be removed to provide the Doppler changes only. We achieve this by using two opposite-sign optical frequency chirps, $k$ and $-k$. These lead to two beat frequencies with same Doppler and opposite OFDR parts.

$$f_1 = f_{Doppler} + f_{OFDR}$$

$$f_2 = f_{Doppler} - f_{OFDR}$$

By averaging these two beats we obtain the Doppler-only part:

$$f_{Doppler} = \frac{(f_1 + f_2)}{2}$$

## Frequency offset between FPs

The frequency offset between the two fibre pairs under test was computed by taking the difference of the mean of Doppler changes measured on each FP. The measurement uncertainty was derived from an approach commonly used for atomic clocks. We identified the noise process at frequency below $10^{-5}$ Hz and extrapolated the MDEV to the averaging time corresponding to the data set length (Fig. S9). This extrapolation is required as the MDEV requires at least two data points to be computed, so the largest averaging time is half of the data set length. Below we show the frequency noise of L1 and L2. While the number of data points in the $10^{-6}$ to $10^{-5}$ Hz range is limited, by calculating the power-law fit of the available points, we identify the noise as white of frequency for both link lengths. We then fit a $t^{-1/2}$ slope to the MDEV at timescales larger than $10^5$ s and extrapolate the MDEV value at the averaging time equal to the data set length (207,306,000 data points). For L2, the presence of some discrete components below $3 \times 10^{-6}$ Hz makes it more challenging to evaluate the noise process. However, we notice that these components appear to lie on a white frequency noise floor. We restrict the power-law fitting between $5 \times 10^{-7}$ Hz and $3 \times 10^{-6}$ Hz in this case. The MDEV suppresses white frequency noise by an additional factor of $\sqrt{2}$ [40], this was corrected by applying the factor to the result of the extrapolation.

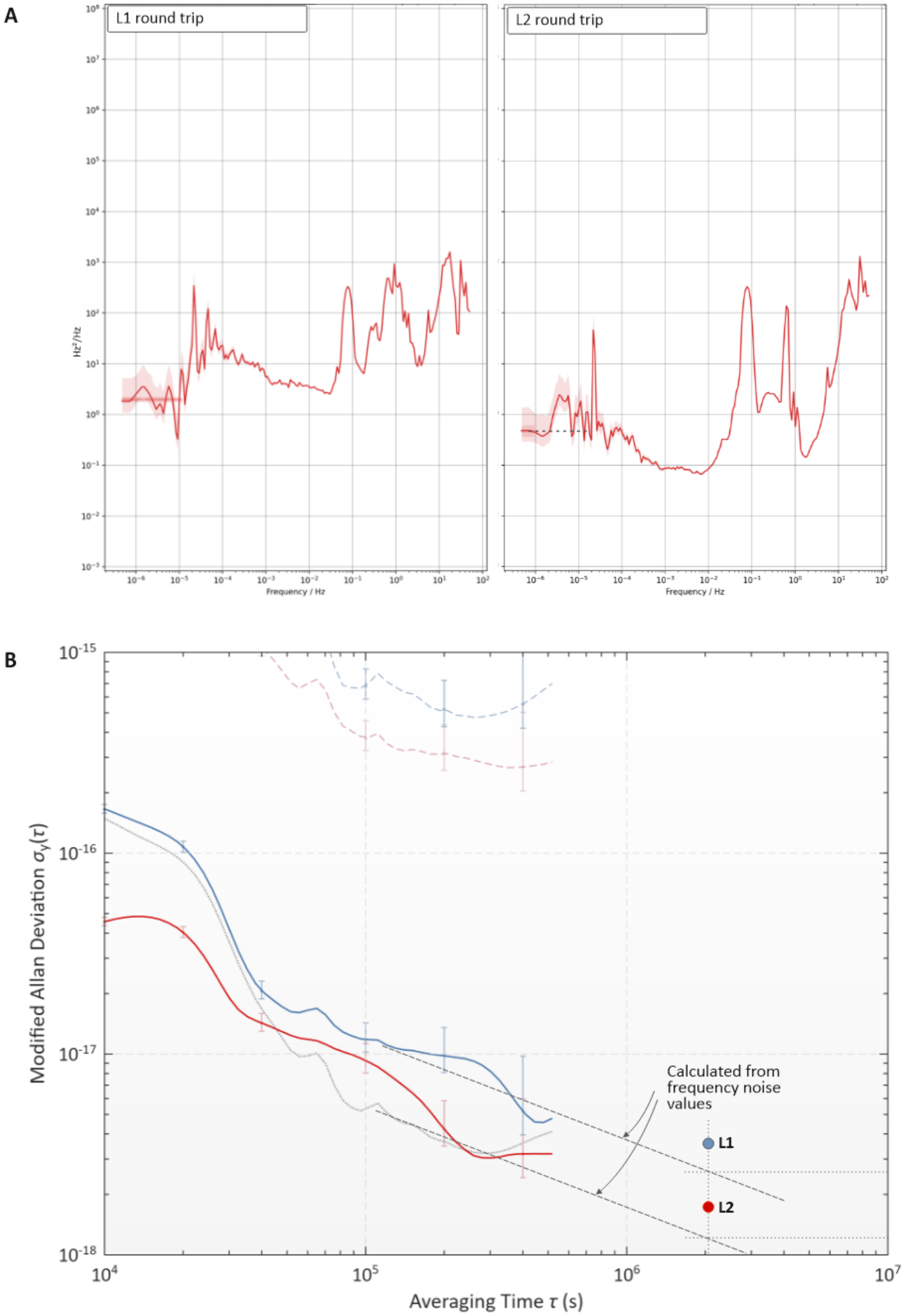

**Fig. S9. Frequency offset measurement uncertainty estimation.** (**A**) Frequency noise of L1 and L2. For the power-law noise estimation, the frequency range between $5 \times 10^{-7}$ and $10^{-5}$ Hz was considered. The shaded area indicates the one-sigma uncertainty of signal power per Fourier-transform frequency bin. (**B**) Extension of the modified Allan deviation. Dark grey dashed lines show the calculated deviation from the frequency noise shown in (A). Blue and red dots show the measurement uncertainty at $2.07 \times 10^6$ s, corresponding to the full duration of the measurement.

## Delay-limited performance

In noise-cancelled links, the round-trip travel time of the light constitutes a limit to the achievable cancellation, as described by Williams et al. in [38]. To evaluate this limitation, we calculate the residual uncorrected phase noise using formula 3.1 in [38] and then convert it into a modified Allan deviation [41]. The delay-limited residual instability for L1 and L2 is shown in Fig. S10 and indicates that the round-trip delay does not constitute a limitation for clock comparison over the link under test.

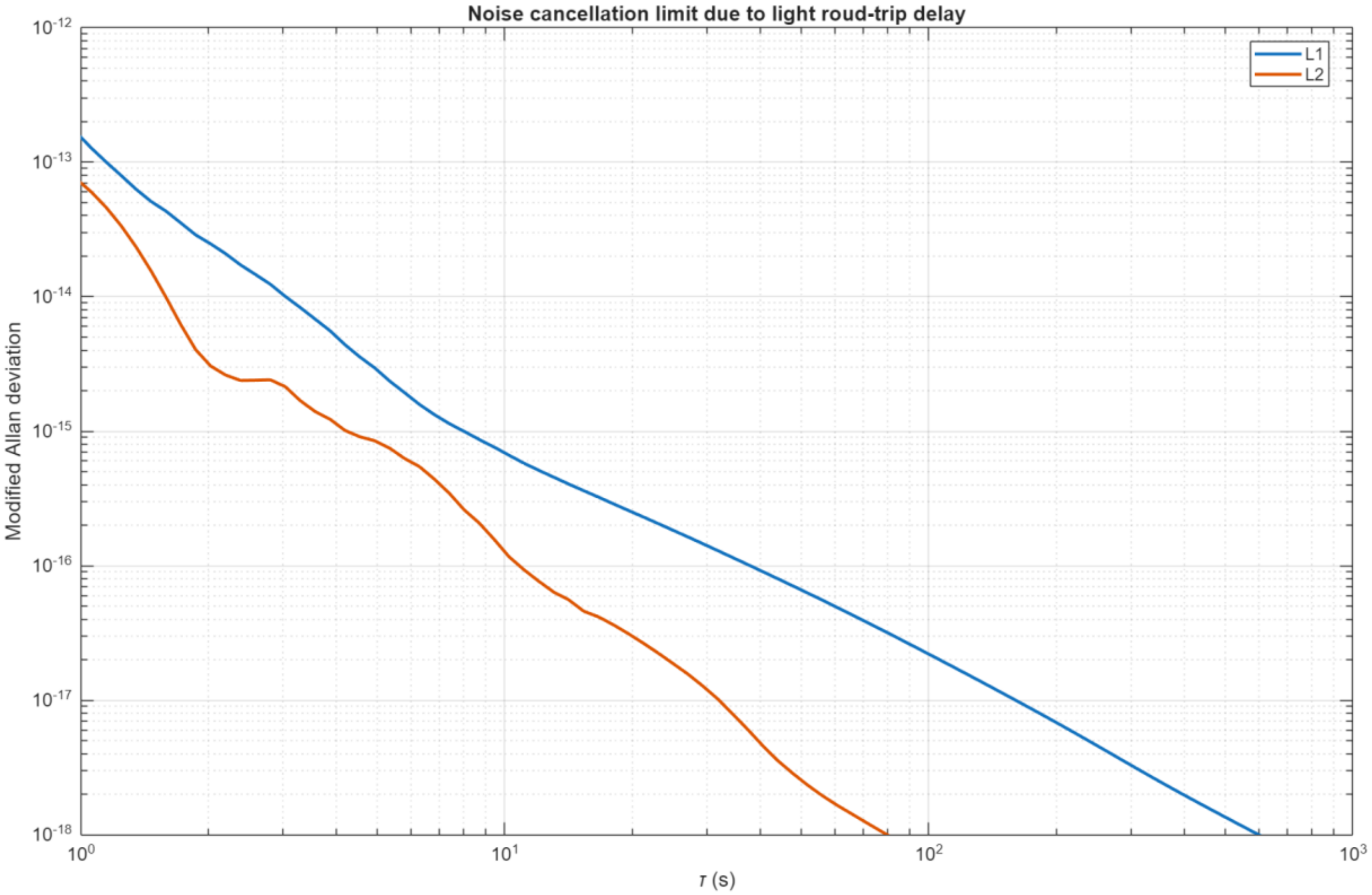

**Fig. S10. Dealy-limited noise cancellation performance for L1 and L2.**

## Choice of L1 and L2 cable sections

Both L1 and L2 cable sections start from the third repeater from the Dublin end of the Dublin-Halifax cable. Cable sections between the CLSs and closer repeaters were not used as they have been repaired in the past. When a cable is repaired, the symmetry of optical path lengths in the cable can be compromised as manual optical splices need to be performed. This would prevent the measurement of the true correlation arising from the cable architecture only, so we excluded this section.

## Contribution to overall instability by CLS-specific conditions

In cable landing stations the two fibres of a fibre pair, which run tightly together within a seafloor cable, typically become separated and connected to different signal conditioning units in equipment racks. The level of correlation that can be maintained between the two optical paths entirely depends on local conditions and can be significantly different. We have investigated these contributions and in Fig. S11 we report instability measurements of first cables spans from the CLSs in Southport and Dublin. These measurements were taken at a later stage with respect to those presented in Fig. 4. When one of the two FPs used previously became unavailable temporarily, we switched to a different fibre pair within the same cable. The switch does not affect the result of the investigation which shows how different CLS setup can lead to different levels of residual FP-to-FP instability.

In our measurements, the contribution of the CLS cannot be entirely isolated from those due to the cable running from the CLS and the first repeater as we did not have access to signal return points past the telecommunication racks to establish a loop-back. However, these do exist and could be exploited in future to suppress CLS contributions, if they are found to be an issue for clock comparison performance.

The FP1-FP2 fractional frequency instability of the cable section between the CLS in Southport and the first repeater of the EXA South cable is shown. This measurement shows significant long-term instability when compared to Fig. 4. The optical signals to and from the seafloor cable are routed through active optical devices to be spectrally combined with data traffic. These devices differ in manufacturer, structure and location for the two FPs. We attribute the high differential instability (poor correlation) to this path asymmetry and thermal effects within the active optical devices employed. This assumption is supported by the measurements in Dublin discussed below.

In the CLS in Dublin, the Irish Sea-crossing EXA South cable section is joined to the trans-Atlantic section. In this location the two FPs do not go through active optics. FP1 is connected directly to the corresponding fibre pair of the Dublin-Halifax cable, while FP2 goes through some passive optics. The instability of FP1 and FP2, and their difference, is shown in the below Fig. S11. The instability is already well below $10^{-17}$ at 1 day averaging, which is compatible with the performance required for better-than-satellite optical clock comparison.

We highlight that the measurements above represent an upper-bound to the instability that would be measured in an actual optical clock comparison test. Indeed, to obtain the above results we measure the difference between two FPs, which includes instability contributions from two sets of active optics, located in different parts of the CLS. However, in a clock comparison measurement only one FP would be used, and the optical signals would only go through one set of active optics.

Should the instability of active optics be found to be still a problem, even when using a single FP, in an actual clock comparison test, measures can be taken to cancel this contribution. By picking off a fraction of the optical signal after the active optical devices, CLS-internal optical measurement loops can be formed to measure the unwanted changes and remove them from clock comparison data. A fraction of the optical power available from monitoring outputs commonly found in the telecommunication equipment chain could be used for this purpose.

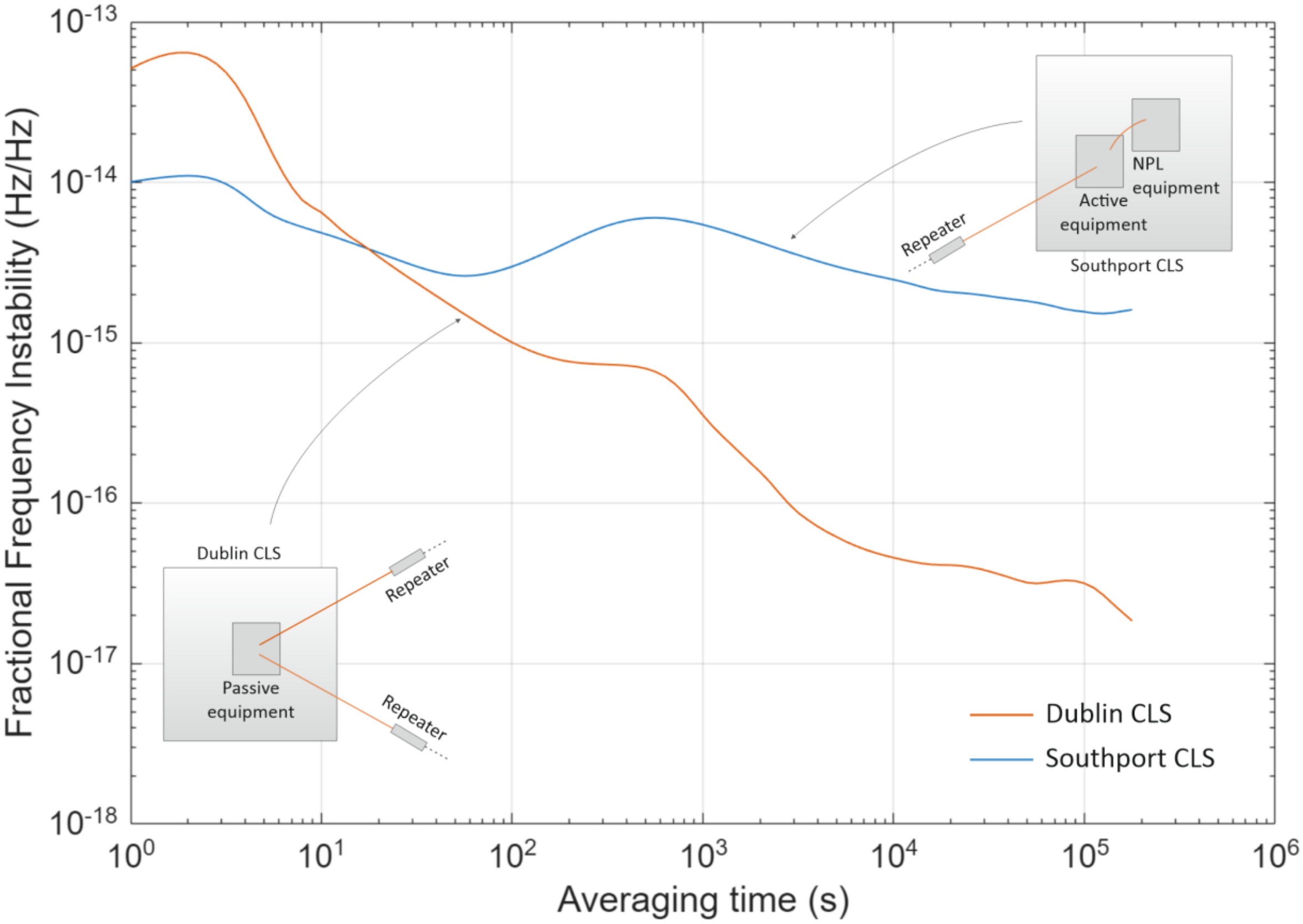

**Fig. S11. Instability contribution by cable landing stations in Southport and Dublin.** Measured instability from the interrogating NPL equipment rack to the first repeater of the Southport-Dublin segment (blue) and between the last repeater before the CLS in Dublin and the first repeater of the Dublin-Halifax segment (orange).

## Coexistence with telecommunications traffic

The presented tests were performed on FP carrying internet traffic, including on neighbouring channels. Bit Error Rate (BER) tests were performed and confirmed that no measurable degradation was generated on data traffic. This is a crucial requirement for scalability of frequency transfer technology to multiple cables of the existing telecommunication infrastructure.

## Thermal stability of seafloor

The remarkably low frequency instability shown in Fig. 2, with respect to on-land links, is attributable to the stable temperatures found on the seafloor, which can vary by less than 300 mK over several years [33]. Larger temperature variations are expected in shallow (< 250 m) coastal waters. However, these regions account for only a 22 % of the total cable length.

## Measurement of common-mode suppression and origin of instability bumps

We measure the common-mode suppression level where the signature of the environmental perturbation can be observed in both the FP instability and the FPs difference. In Fig. S12 we observe three increased-instability peaks, occurring at approximately 0.4, 5 and $18 \times 10^4$ s. In the Allan deviation, periodic frequency changes result in an increased measured instability at an averaging time t approximately half of the period T of the change (t=0.305 T for a sinusoidal signal) [42]. The peaks in Fig. S12 (B) correspond to the spectral peaks in Fig. S12 (A) and are associated with microseisms (0.08 Hz) [43], tidal current-induced strumming (0.5-5 Hz) and tide-induced effects (2.5 and 5 $10^{-5}$ Hz) [34].

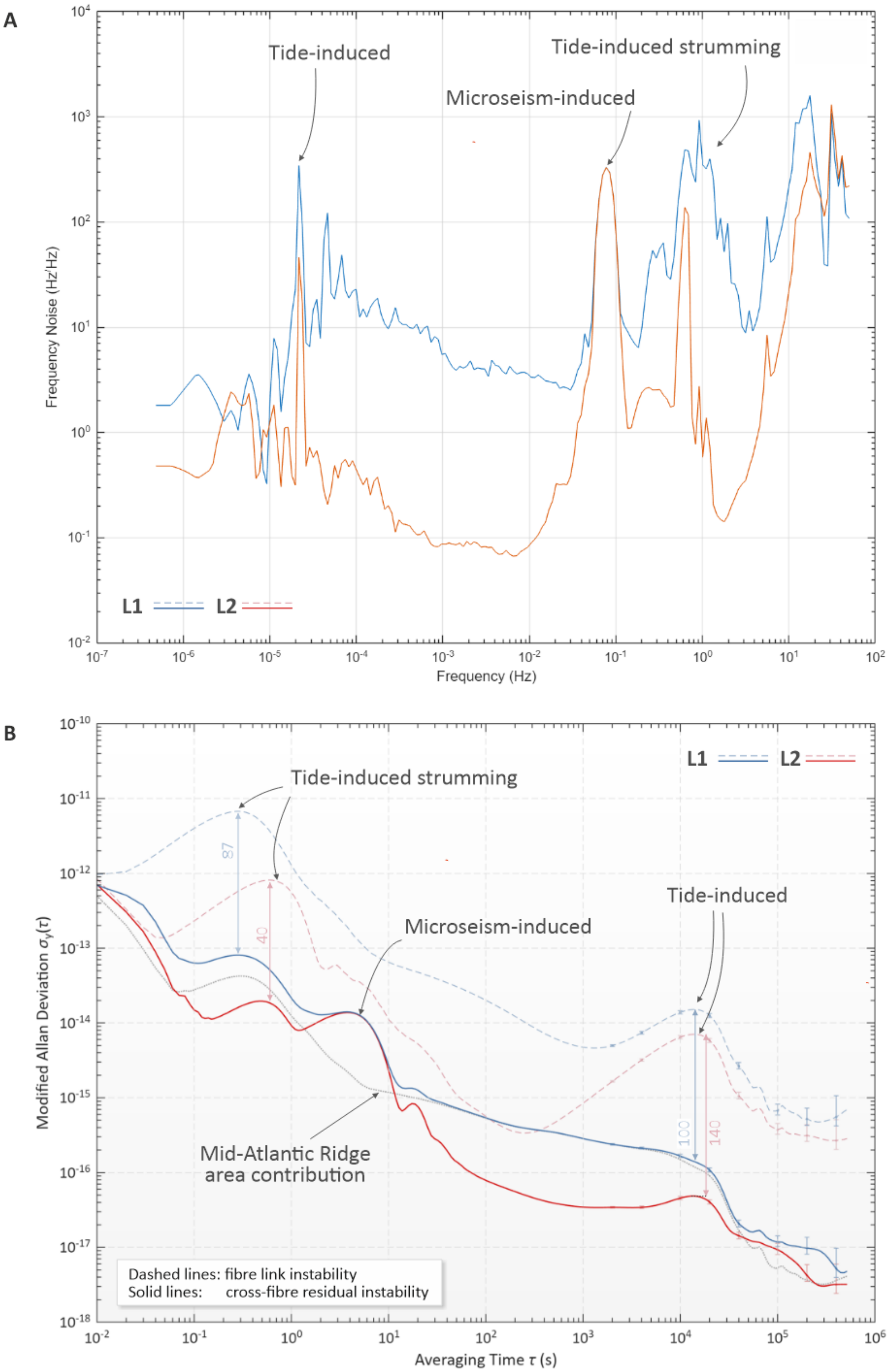

**Fig. S12. Environmental origin of frequency noise and Allan deviation features.** (**A**) Frequency noise of the FP1-FP2 measurement for L1 and L2. (**B**) Corresponding instability bumps in the Modified Allan Deviation shown in Fig. 4.

## Optical clock map

We have compiled the map in Fig. 1 to the best of our knowledge and do not aim to provide an exhaustive census. It aims to give a sense of the number of optical clocks in the world and their geographical distribution in the context of future networks. We have included operating clocks as well as those in development. Below is the list of the labs shown Fig. 1, in alphabetical order for each continent. Multiple clocks, often of different atomic species, exist in many of these labs. Atomic systems that might still be linked to future atomic clock networks, but are not designed to be operated as clocks or participate in frequency comparisons, are not included in this list.

**Table S2. Laboratories shown in Fig. 1.**

| Country | Laboratory |
| --- | --- |
| **Europe** | |
| Austria | BEV |
| Czech Republic | ISI/CMI |
| France | LNE-OP |
| Finland | VTT |
| Germany | PTB, LUH |
| Italy | INRIM |
| Poland | UMK |
| Russia | VNIIFTRI, FIAN, MEPhI |
| Switzerland | METAS |
| Sweden | RISE |
| Spain | ROA |
| Turkey | UME/TUBITAK |
| United Kingdom | NPL, University of Birmingham, Imperial College, Sussex |
| **Asia** | |
| China | NTSC, NIM, USTC, ECNU, APM, HUST, TU |
| India | CSIR-NPL |
| Japan | NICT, NMIJ, RIKEN/UoT |
| Russia | ILP |
| Singapore | CQT/NUS |
| South Korea | KRISS |
| **North America** | |
| Canada | NRC |
| United States | NIST, JILA, USNO |
| **Australia/Oceania** | |
| Australia | UWA |